\documentclass[11pt,a4paper]{article}
\usepackage[T1]{fontenc}
\usepackage[utf8]{inputenc}
\usepackage{lmodern}
\usepackage{mathpazo}
\usepackage[scaled=.91]{helvet}
\usepackage{microtype}
\usepackage[margin=26mm,top=25mm,bottom=25mm,headheight=15pt,headsep=9mm]{geometry}
\usepackage{booktabs,tabularx,array,enumitem,titlesec,fancyhdr}
\usepackage{graphicx,tikz}
\usetikzlibrary{arrows.meta}
\usepackage{xurl,hyperref}
\definecolor{ink}{HTML}{182D40}
\definecolor{sea}{HTML}{006660}
\definecolor{muted}{HTML}{405767}
\definecolor{wash}{HTML}{EDF5F4}
\newcommand{\paperauthor}{Alexandre Dulaunoy and Cédric Bonhomme}
\newcommand{\paperaffiliation}{CIRCL, Luxembourg}
\newcommand{\papertitle}{Analysing foreign information manipulation and interference (FIMI) and disinformation with MISP}
\title{\papertitle}
\author{\paperauthor}
\date{24 December 2026}
\hypersetup{colorlinks=true,urlcolor=sea,citecolor=sea,linkcolor=sea,
 pdftitle={\papertitle},pdfauthor={\paperauthor},
 pdfsubject={CIRCL, Luxembourg. Creative Commons Attribution 4.0 International (CC BY 4.0)},
 pdfkeywords={FIMI, disinformation, MISP, provenance, analyst data, STIX}}
\renewenvironment{abstract}{\begingroup\small\lead{Abstract}}{\par\endgroup}
\newcommand{\code}[1]{{\small\texttt{#1}}}
\newcommand{\lead}[1]{\textbf{#1}\enspace}
\newcommand{\gh}[2]{\href{https://github.com/MISP/#1/pull/#2}{\##2}}
\newcommand{\rev}[3]{\href{https://github.com/MISP/#1/tree/#2}{\texttt{#3}}}
\newcommand{\labeltext}[1]{{\sffamily\bfseries\color{sea}\small #1}}
\newcommand{\tcaption}[2]{\par\smallskip{\small\noindent\labeltext{#1}\enspace #2\par}\medskip}
\newcolumntype{Y}{>{\raggedright\arraybackslash}X}
\newcolumntype{L}[1]{>{\raggedright\arraybackslash}p{#1}}
\titleformat{\section}{\sffamily\Large\bfseries\color{ink}}{\textcolor{sea}{\thesection}}{.65em}{}
\titleformat{\subsection}{\sffamily\large\bfseries\color{ink}}{}{0pt}{}
\titlespacing*{\section}{0pt}{1.2ex}{.55ex}
\titlespacing*{\subsection}{0pt}{1ex}{.3ex}
\setlist{nosep,leftmargin=1.5em,itemsep=3pt}

\begin{document}
\thispagestyle{plain}
{\sffamily\small\bfseries\color{sea}Preprint intended for presentation at FIRST CON 2027\hfill 24 DECEMBER 2026\par}
\vspace{2mm}
{\sffamily\bfseries\fontsize{22}{25}\selectfont\color{ink}\raggedright
\papertitle\par}
{\sffamily\large\bfseries\paperauthor\enspace{\normalfont\sffamily\normalsize\paperaffiliation}\par}
{\small\textcopyright{} 2026 \paperauthor\enspace\textperiodcentered\enspace
\href{https://creativecommons.org/licenses/by/4.0/}{Creative Commons Attribution 4.0 (CC BY 4.0)}\par}
\vspace{3mm}
{\color{sea}\hrule height 1pt}
\medskip
\begin{abstract}
This paper shows how analysts can use MISP, an open-source threat intelligence platform, to investigate foreign information manipulation and interference (FIMI) and disinformation. Evidence that a message circulated may tell us little about who coordinated its spread or what effect it had. The MISP standard lets analysts record these as separate questions and link each assessment to the evidence that supports or challenges it. Recent additions to MISP and its data libraries support this work from initial collection through review, correction and sharing with partners. We map guidance from the European External Action Service to MISP records and illustrate their use with examples from the Mueller report and VIGINUM's investigation of Rokh Solis. In a fictional case, we test whether a partner can trace a correction back to the original assessment and a reviewer's objection. In MISP 3.0.2, the Event JSON export preserved both source links and the link to the original assessment. The tested STIX 2.1 conversion lost all three. These results show why analysts need to check that recipients can reconstruct the reasoning behind a shared assessment.
\end{abstract}
\smallskip
\section{What can the next analyst conclude?}
At 09:35 a duty analyst reads two accounts of a water shutdown notice. At 10:05 the reporting desks disclose that they used the same archived page. The analyst can count two publications and one documented capture. Who issued the notice and whether the shutdown will happen remain separate questions.

\subsection{What analysts need to hand over}
Gouliev and Spillane's review of 30 sources covering 24 instruments identifies a gap between sharing information and consistently assessing evidence across campaigns~\cite{review}. An analyst taking over a case needs to know which reports share an origin, what the collector could inspect and why a colleague revised an assessment. Feedback on the MISP review workflow raised a further question. How can a team see what work remains when a reviewer has examined a claim and still disputes it?

\subsection{Why MISP fits this problem}
A desk can keep the archived page, the two reports and the competing interpretations in one case file. It can link a correction to the original assessment, retain the objection on the disputed version and share the permitted evidence with another organisation. The recipient can trace the reasoning and reach a different conclusion. This is especially useful in FIMI investigations, where evidence that a message circulated may establish very little about who organised its spread or what effect it had.

We follow the MISP Book's fictional Lydora exercise~\cite{book}. Drawing on the W3C model of provenance and derivation~\cite{prov}, we examine one source's contribution to one judgment at a time. We also tested the Mueller and Rokh Solis cases on a live MISP instance. Only Lydora enters the conversion experiment. Our assessment covers changes through 24 December 2026.

\newpage
\section{A short guide to MISP and its standard format}
The European External Action Service (EEAS) describes FIMI as intentional, coordinated manipulation with potential harm to values or political processes. Disinformation involves false or misleading information spread for gain or deliberate deception, with potential public harm~\cite[p.~4]{first}. A genuine document can be used manipulatively. A false notice can be an honest mistake. An analyst can begin recording either before intent or foreign involvement is known.

\subsection{How a case travels between teams}
MISP lets analysts work on the same case and control which partners can see it~\cite{misp}. They start a case file called an \textbf{Event}. An \textbf{Attribute} records a single value such as a web address. An \textbf{Object} groups related Attributes, such as the address, time and text of a page capture. An \textbf{Event Report} tells the story and can point readers to those records.

The \emph{MISP standard} is a family of open specifications~\cite{formats}. The core format describes how to exchange an Event as JSON (JavaScript Object Notation), a structured text format. A universally unique identifier (UUID) lets two systems refer to the same record even if their local numbers differ. Object templates define which fields belong together. Taxonomies supply consistent labels. Galaxies give shared concepts, such as named techniques, their own identifiers. Teams can therefore add FIMI concepts while retaining the same Event format. Support for Analyst Data and the local Review tab depends on the software version (Section~10).

{\small
\begin{tabularx}{\linewidth}{@{}L{.26\linewidth}Y Y@{}}
\toprule
\textbf{Analyst's task} & \textbf{MISP record} & \textbf{Example or question}\\
\midrule
Keep the case private & Event and distribution settings & Start within the analyst's organisation.\\
Preserve a source & Text Attribute or page capture Object & What appeared, where and when?\\
Connect records & Object Reference such as \code{cites} & Which passage informs this judgment?\\
Find similar questions & Taxonomy tag on a judgment Attribute & Retrieve assessments of authenticity, whatever the conclusion.\\
Compare behaviour & Galaxy cluster identified by UUID & Has another case used the same impersonation technique?\\
Preserve disagreement & Analyst Data comprising Notes, Opinions and Relationships & A Note expresses a judgment. An Opinion can dispute it. A later Note links back to the original.\\
\bottomrule
\end{tabularx}\par}
\tcaption{Table 1.}{How a desk builds a case. Analysts can start with one observation and add structure as new questions arise.}

\subsection{Reading an Event without the interface}
The first Attribute in the Lydora Event~\cite{book} records a single observation.
\begin{flushleft}
\footnotesize\ttfamily
\{ "uuid": "695d0217-718b-5fa7-944d-2fbd6adee6b0", "category": "Other",\\
\hspace*{1em}"type": "text", "distribution": "0", "to\_ids": false, "disable\_correlation": true,\\
\hspace*{1em}"value": "C1 \textemdash{} Lydora archive extract, 09:20 UTC. The water notice appeared on the page." \}
\end{flushleft}
Here, \code{distribution} limits the record to the organisation. The desk has disabled intrusion detection use and automatic correlation for this text. An analyst can still cite this observation by UUID. Figure~1 shows how the correction does so.

\newpage
\section{A correction that preserves the disagreement}
The Lydora notice claims that water service will stop for seven days. The scenario supplies a ground truth for training, but the useful exercise is to make each decision using only what the duty desk knew at the time~\cite{book}. All times below are UTC on 11 November 2026.

\lead{09:20 to 09:45.}
An archive extract (C1) records the notice. Two accounts, R1 and R2, carry matching wording. At 09:35 the desk writes Note N1, suggesting that the accounts may independently confirm appearance. At 09:45 a reviewer points out that neither desk supplied a distinct capture identifier. The reviewer assigns an Opinion of 15 to N1. On MISP's 0--100 scale this expresses low agreement with that particular assessment. It says nothing about the reliability of the water authority or the probability of a shutdown.

\lead{10:05 to 10:15.}
The joint desk confirms that both accounts used C1. The analyst records the confirmation as R3 and writes N2. There is one documented acquisition. Independent confirmation remains unestablished. N2 cites C1 for the appearance and R3 for the common origin. The Opinion stays on N1. A desk can finish examining N1 while disagreeing with it (Figure~5).

\begin{center}
\begin{tikzpicture}[x=1cm,y=1cm,
 card/.style={draw=muted,rounded corners=2pt,align=center,minimum width=4.25cm,
 minimum height=1.12cm,inner sep=3pt,font=\sffamily\small},
 edge/.style={-{Stealth[length=2.2mm]},line width=.85pt,draw=sea},
 verb/.style={fill=white,inner sep=2pt,text=sea,font=\sffamily\footnotesize}]
\node[card,fill=wash] (n2) at (2.35,0) {\textbf{N2 \enspace Correction}\\One acquisition};
\node[card] (n1) at (11.85,0) {\textbf{N1 \enspace Initial Note}\\Possibly independent};
\node[card] (c1) at (2.35,-2.62) {\textbf{C1 \enspace Extract}\\Notice on page};
\node[card] (r3) at (7.10,-2.62) {\textbf{R3 \enspace Desk report}\\Shared origin};
\node[card,dashed] (o) at (11.85,-2.62) {\textbf{Opinion \enspace 15}\\Reuse is plausible};
\draw[edge] (n2) -- node[verb]{supersedes} (n1);
\draw[edge] (n2) -- node[verb]{supported-by} (c1);
\draw[edge] (n2.south east) -- node[verb,pos=.53]{supported-by} (r3.north);
\draw[edge,dashed,draw=muted] (o) -- node[verb,text=muted]{subject} (n1);
\end{tikzpicture}
\end{center}
\tcaption{Figure 1.}{The six Analyst Data records are two Notes, one Opinion and three solid arrows. The dashed arrow is the Opinion's subject field. C1 and R3 are Attributes. The two initial reports appear in the Notes' text and have no separate nodes in this compact fixture.}

\lead{14:00.}
In the extended exercise the authority disavows the notice through a verified channel. A separately maintained operations log shows no corresponding scheduled shutdown for the district and period. Before treating the log as independent, the analyst checks who supplies it, how quickly it updates and whether it merely repeats the clarification. Both checks bear on the alleged plan. Only the clarification directly addresses whether the authority issued the notice.

\lead{Handover.}
\emph{The notice appeared on the archived page. Both news accounts used that capture. The authority denies issuing the notice and the district log contains no corresponding planned shutdown. We have not identified the creator.} This wording preserves the evidence for circulation, limits the operational conclusion to the period checked and leaves intent open.

\subsection{Following the notice across channels}
In the larger training case, a second channel distributes a PDF with the same SHA-256 digest. If authorised, retain the digest, source locator, publication and acquisition times, then inspect matching Attributes in the Correlation view. Record a Sighting with time and source for each subsequent observation of the tracked value. This supports a statement about reuse. Two Sightings cannot quantify audience size, and a shared file alone cannot distinguish coordination from ordinary republication. Keep a separate discussion about water service unlinked until there is evidence connecting it to the notice~\cite{book}.

\newpage
\section{Making dependence and missing observations searchable}
The compact exercise is enough to reconstruct one correction. For comparisons across cases, a reviewer may also need to ask which extracts share an origin, or which searches failed for lack of access. The structured exercise uses \code{page-capture}, \code{intelligence-report}, \code{intelligence-source-assessment} and \code{intelligence-judgment} Objects~\cite{book}. Two additional templates make those questions explicit~\cite{objects}.

\subsection{The contribution depends on the proposition}
An \code{evidence-use} Object records one passage's contribution to one judgment. The required fields are contribution, dependence and rationale. The optional \code{access} field records what the assessor could inspect. In Section~8, \code{original} means access to the full report. The analysts had no access to the underlying platform data. Use \code{describes} for the link to the judgment Object, \code{references} for the source report and \code{based-on} for known original material. These are Object References. Figure~1 uses Analyst Relationships, which can originate on Notes. Keep the two mechanisms distinct when writing queries.

{\small
\begin{tabularx}{\linewidth}{@{}L{.27\linewidth}L{.26\linewidth}Y@{}}
\toprule
\textbf{Passage and question} & \textbf{Contribution and dependence} & \textbf{Rationale to preserve}\\
\midrule
R2 on appearance & \code{support}, \code{shared-origin} & R1 and R2 both derive from C1. Count one acquisition for this claim.\\
R2 on authorship & \code{context}, \code{shared-origin} & The logo repeats the same assertion of identity. R2 supplies no issuer check.\\
R3 on independent capture & \code{contrary}, \code{unknown} & The desk identifies reuse. How it verified the reporting chain still needs documentation.\\
Operations log on the scheduled shutdown & \code{contrary}, \code{independent} if verified & Identify the separate custodian and update process. Compare them with the origin of the denial.\\
\bottomrule
\end{tabularx}\par}
\tcaption{Table 2.}{Illustrative coding choices for the extended case. An assessor can also mark partially shared material and identify precisely which part is new.}

\subsection{Record the search that produced the result}
A \code{collection-scope} Object requires a question, channel and coverage. Record the method, interval, language, collection time and limitations where known. For the shutdown question, a completed query of a relevant register with no entry supports \code{no-match}. An inaccessible archive warrants \code{unavailable}. A channel omitted from the plan is \code{not-examined}. The other coverage values are \code{observed} and \code{unknown}. Create separate records when access or language changes. A negative result outside the register's coverage carries little weight.

To compare cases, retrieve the appearance judgments, follow incoming \code{describes} links and group known acquisitions by identifier. Report unknown origins separately. Two archives may still derive from one provider.

\subsection{Keep assessment scales separate}
Use the \code{admiralty-scale} taxonomy for source reliability and information credibility, and the confidence field of an intelligence judgment for the analyst's assessment of its basis. Keep reviewer agreement in an Opinion. A usually reliable publisher may reproduce a poorly sourced claim. A reviewer can agree with a low-confidence judgment precisely because it states the limits of the evidence.

\newpage
\section{Moving from an incident to a FIMI assessment}
The first EEAS report organises investigation around Actor, Behaviour, Content, Degree and Effect (ABCDE)~\cite[pp.~27--31]{first}. The MISP \code{fimi-incident-review} Event template uses these headings to prompt an Event Report~\cite{template}. Answering the prompts may lead the analyst to close a case without making a FIMI determination.

{\small
\begin{tabularx}{\linewidth}{@{}L{.16\linewidth}Y Y@{}}
\toprule
\textbf{Dimension} & \textbf{Evidence to retain} & \textbf{Question still open in Lydora}\\
\midrule
Actor & Publisher account, claimed identity and independently verified issuer channel & Who controlled the account at publication time?\\
Behaviour & Branding comparison, capture sequence and distribution links & Was impersonation deliberate? Were the publishers acting together?\\
Content & Exact wording, document version, language and context & Did translations alter the claim?\\
Degree & Time-bounded shares and views, platform coverage and duplicate handling & How many distinct people saw it?\\
Effect & Relevant outcome measures, timing, comparison population and alternatives & Did exposure cause a change in behaviour?\\
\bottomrule
\end{tabularx}\par}
\tcaption{Table 3.}{An analyst's crosswalk. A correction issued by the authority is a response. To evaluate its effect, define a subsequent outcome and a way to measure it~\cite[pp.~20--22]{second}.}

\subsection{Which claim and which channel?}
Apply \code{fimi-evidence:scope="incident"} and \code{fimi-evidence:claim-type="appearance"} to the judgment Attribute in the structured case~\cite{tax}. Other scopes are operation and campaign. Authenticity, coordination, attribution, effect and response each warrant their own question. In a Note-only workflow write the scope and question in the Note. Applying all the tags to the Event would lose the pairing.

The EEAS Exposure Matrix classifies channels~\cite[pp.~14--19]{third}. The optional \code{fimi-exposure} taxonomy distinguishes official state channels, state-controlled outlets, state-linked channels and state-aligned channels~\cite{tax}. Record the state considered, period, assessor, evidence, contrary indications and date in a Note on the channel Attribute. A state-aligned channel remains unattributed. It requires corroborating technical and behavioural indications of repeated interaction or alignment with attributed infrastructure. A repeated slogan cannot carry that assessment. In Lydora the analyst leaves the channel unclassified.

\subsection{What persists across incidents?}
An Information Manipulation Set (IMS) groups persistent behaviours and resources whose operator may be unknown~\cite[pp.~4, 28--29]{fourth}. Five entries in the \code{fimi-ims} galaxy follow the fourth EEAS report~\cite{galaxy}. For example, it describes Storm-1516 as Russia-aligned and unattributed. Preserve that assessment's source and date. A match with a named set is a lead to compare incidents. A claim of common control requires its own supporting evidence.

\newpage
\section{Adapting the model as requirements change}
A new framework may change what a team asks, which concepts it shares or what a recipient must be able to reconstruct. Those are different engineering requirements. Three recent changes illustrate the distinction.

\subsection{Preserving the meaning of a technique}
In Lydora an analyst can compare imitation of the authority's branding with DISARM T0099.003, \emph{Impersonate Existing Organisation}~\cite{disarm}. The identifier indexes behaviour. It cannot identify the operator. Even a stable identifier has limited value if a reader cannot recover the definition used at the time.

The DISARM maintenance change in MISP Galaxy~\cite{galaxy} preserved 564 entry identifiers across four catalogues and pinned the sources to a matching upstream revision. The maintainers removed 218 links derived from an empty external identifier and kept 354 links with resolvable destinations. Another 102 historical links to 33 absent targets remained documented for reconciliation. Assigning a nearby technique to fill a missing target would silently change earlier analyses. A framework update should preserve the citation and make unresolved mappings visible.

\subsection{Adding an investigative standard of proof}
The US Special Counsel's report explains that a failure to establish particular facts can coexist with evidence bearing on them~\cite[vol.~I, p.~2]{doj}. A reader converting the report into an event graph risks conflating testimony with a finding or treating participation in a public event as evidence of knowing coordination. The same issue arises when interpreting platform investigations.

The \code{investigative-statement} Object records a speaker's account, its form and a locator. The \code{investigative-finding} Object records one proposition, the authority's finding and the source location, with room for its standard and limitations~\cite{objects}. The \code{investigative-assessment} taxonomy offers four conclusion values for a finding Attribute. Use \code{established}, \code{not-established}, \code{refuted} or \code{no-determination} according to the source's explicit conclusion~\cite{tax}. Silence and redaction alone select none of these. Keep the reviewing analyst's judgment separate.

Two further IMS entries distinguish the Internet Research Agency social media campaign from the DCLeaks and Guccifer 2.0 release operation~\cite{galaxy,doj}. The MISP editors derived these groupings from the report. A person sharing a publication may be outside the set even if the publication itself is relevant.

\subsection{A rule for choosing an extension}
Start with a report prompt when the need is a question. Use a taxonomy when teams need the same filter, a versioned Object when fields repeat together, and a Galaxy value when a concept needs a stable shared identity. Retain dated judgments and dissent in case records. If a reader loses the subject of an assertion during exchange, adding vocabulary cannot repair that loss. The exchange experiment in Section~9 tests this last boundary.

\newpage
\section{A worked case from the Mueller report}
What does a message celebrating publicity for a rally tell us about coordination? Volume~I of the Special Counsel's report lets us compare a single communication with two findings of different scope~\cite{doj}. S1, F1 and F2 paraphrase the public report. J1 is an analyst's interpretation for this exercise.

\lead{S1. Record the communication.}
On 23 August 2016, the Facebook persona \emph{Matt Skiber} sent a message celebrating a post by Donald Trump about a Miami event. The Office attributes the persona to the Internet Research Agency (IRA)~\cite[vol.~I, p.~34, n.~105]{doj}. In an \code{investigative-statement} Object, enter the persona as the speaker, \code{correspondence} as the record form and the message date as \code{statement-time}. The locator identifies the report passage. The analyst has read the published account and has no independent copy of the message.

\begin{center}
\begin{tikzpicture}[x=1cm,y=1cm,
 box/.style={draw=muted,rounded corners=2pt,align=center,minimum width=4.55cm,
 minimum height=1.38cm,inner sep=3pt,font=\sffamily\small},
 edge/.style={-{Stealth[length=2mm]},draw=sea,line width=.8pt},
 verb/.style={font=\sffamily\footnotesize,text=sea,fill=white,inner sep=1.8pt}]
\node[box,fill=wash,minimum height=1.12cm] (j) at (0,0) {\textbf{J1 \enspace Analyst judgment}\\What does this message show?};
\node[box] (s) at (-5,-2.62) {\textbf{S1 \enspace Message}\\Reaction to publicity\\\footnotesize No conclusion tag};
\node[box] (a) at (0,-2.62) {\textbf{F1 \enspace Interference}\\IRA social media campaign\\\texttt{established}};
\node[box] (b) at (5,-2.62) {\textbf{F2 \enspace Coordination}\\Agreement on interference\\\texttt{not-established}};
\draw[edge] (j.south west) -- node[verb]{cites} (s.north);
\draw[edge] (j.south) -- node[verb]{cites} (a.north);
\draw[edge] (j.south east) -- node[verb]{cites} (b.north);
\end{tikzpicture}
\end{center}
\tcaption{Figure 2.}{Three Object References give the reader context for J1. The source of all three cited records is one report. Each conclusion tag belongs on its own \code{finding} Attribute~\cite{objects,tax}.}

\lead{F1 and F2. Preserve the Office's conclusions.}
On page~35 the Office finds that Russia interfered in the 2016 US presidential election through the IRA social media campaign. Give this \code{investigative-finding} the tag \code{investigative-assessment:conclusion="established"}. Page~2 addresses a different proposition. The Office did not establish that the Trump Campaign coordinated with the Russian government in its election interference. Enter \code{not-established} under the same predicate on F2. Record the Office's test in the \code{standard} field. Coordination required a tacit or express agreement. Responsive actions alone fell short of that test~\cite[vol.~I, pp.~2, 35]{doj}.

\lead{J1. Assess the narrower question.}
The sender could have seen the post without any prior contact with its author. The message alone cannot establish an agreement. Record this reasoning in an \code{intelligence-judgment} and tag its \code{judgment} Attribute with \code{fimi-evidence:scope="incident"} and \code{fimi-evidence:claim-type="coordination"}.

\lead{Check the handover.}
In the \href{https://github.com/adulau/fimi-misp-paper/blob/982a5122508dc7527bb7a1b56bf1d03a72bb669b/examples/mueller-ira.json}{companion MISP Event}, follow the three \code{cites} links from J1. Filtering the finding Attributes for \code{established} should return F1 alone. F2 records that the investigation fell short of its stated test. Coding it as \code{refuted} would assert that the Office established the opposite.

\newpage
\subsection{When the authority leaves a question undecided}
A source can apply a test and find that the evidence falls short, or it can expressly decline to reach an ultimate conclusion. A \href{https://github.com/adulau/fimi-misp-paper/blob/ff66ee17750ee02a077f9489a13e7555f958eeca/examples/mueller-volume-ii.json}{second training Event} illustrates the distinction using Volume~II. The cards in Figure~3 show how a reader can retrieve each conclusion separately~\cite{doj,tax}.

\newcommand{\findingcard}[3]{%
\noindent\begin{minipage}[c]{.535\linewidth}%
\includegraphics[width=\linewidth]{screenshots/#1.png}%
\end{minipage}\hfill
\begin{minipage}[c]{.435\linewidth}%
\raggedright\small\labeltext{#2}\par\smallskip #3%
\end{minipage}\par}
\findingcard{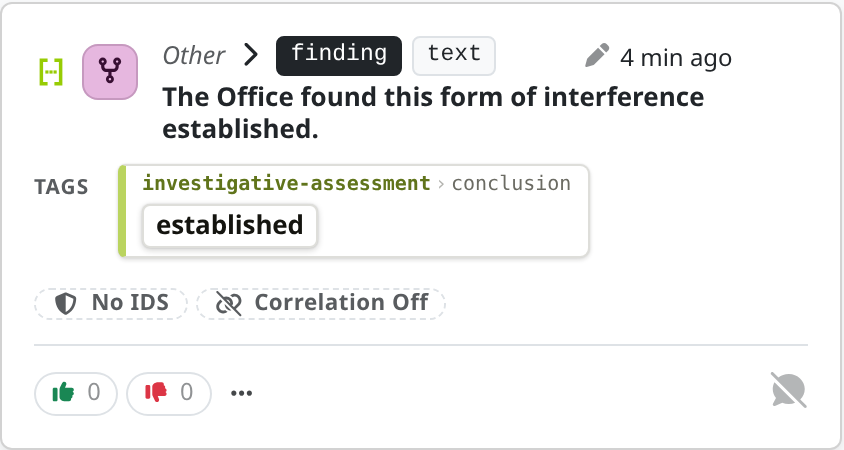}{F1\enspace Interference}{Volume~I, p.~35. The Office found interference through the IRA social media campaign established. Read the finding with the proposition it qualifies.}
\findingcard{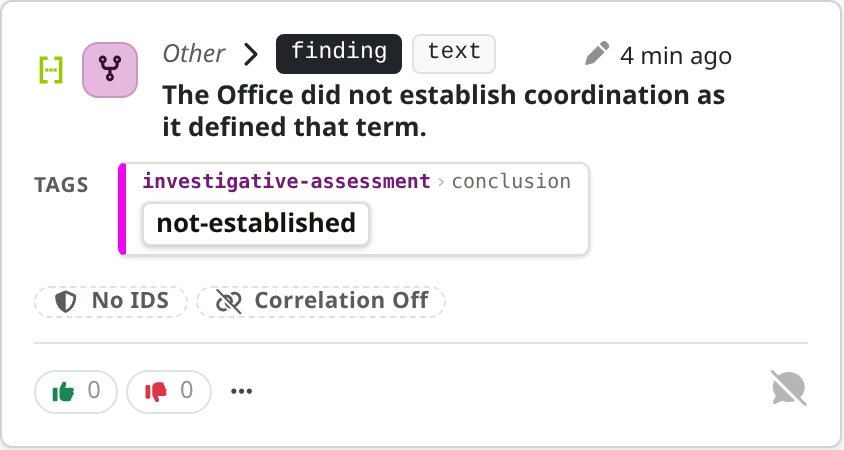}{F2\enspace Coordination}{Volume~I, p.~2. The Office applied its agreement test and did not establish coordination. This outcome leaves open the possibility of relevant evidence.}
\findingcard{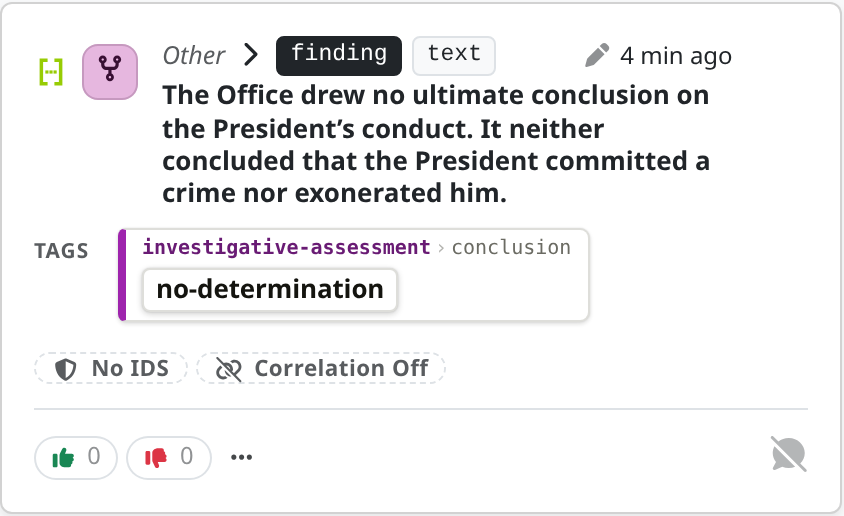}{F3\enspace An undecided question}{Volume~II, pp.~1--2, 182. The Office declined to make a traditional prosecutorial judgment. It drew no ultimate conclusion about obstruction of justice and expressly declined to exonerate the President.}
\tcaption{Figure 3.}{A read-only analyst's view of three finding Attributes in MISP 3.0.2. The cards paraphrase the report. Relative times refer to the training import.}

\lead{J2. Check the proposed summary.}
Would a summary describing the report as exoneration be accurate? The final passage rules out that reading. Two \code{evidence-use} Objects describe J2. One references the introduction as context. The other references the conclusion as support. Both carry \code{shared-origin} because the same Office produced both passages in one report.

\lead{Live test.}
We imported both unpublished, organisation-only Events using the bundled Object templates. A read-only analyst retrieved all eight Objects, 40 Attributes and eight Object References through the Event view and JSON search. Exact tag searches returned F1, F2 and F3 for their respective conclusions and no match for \code{refuted}.

\newpage
\section{Rokh Solis and the French municipal elections}
What can a burst of comments tell an election analyst about a campaign's effect? In June 2026, VIGINUM described Rokh Solis, an Information Manipulation Set targeting La France Insoumise and several of its candidates in the French municipal elections of 15 and 22 March. Four websites shared technical features and received coordinated promotion. Two further sites took apparently opposing positions, one endorsing a site in the first group and the other warning about it. VIGINUM interpreted the opposition as staged~\cite[pp.~1, 14--16]{viginum}. Grouping sites by political stance alone could split one operation in two.

\subsection{Reconstruct the denominator}
The \href{https://github.com/adulau/fimi-misp-paper/blob/da0bcb3359dae9fab53a99376f8d64a9685fd4ce/examples/rokh-solis.json}{Rokh Solis training Event} records a \code{collection-scope} for three Facebook pages. Two pages targeting the Roubaix candidate fall outside the count. VIGINUM reports that many accounts disappeared after press coverage on 9 March~\cite[p.~9]{viginum}. Our observations come from the published report. We did not collect platform data.

VIGINUM counted 338 comments from 138 accounts. Of these, 48 commented on at least two pages, including three on all three. The counts imply that $138-48=90$ accounts commented on exactly one page, $48-3=45$ on exactly two, and three on all three. On one video, nine of 18 visible comments appeared at 12:40 on 21 February. The report does not say how many authors of those nine comments also belonged to the group of 48.

\begin{center}
\begin{tikzpicture}[
 box/.style={draw=sea,rounded corners=2pt,align=center,inner sep=5pt,font=\small},
 src/.style={box,fill=wash,text width=4.35cm,minimum height=1.26cm},
 dst/.style={box,text width=5.7cm},
 edge/.style={-{Stealth[length=2mm]},thick,draw=sea},
 verb/.style={midway,fill=white,inner sep=2pt,font=\sffamily\footnotesize,text=sea}]
\node[src] (timing) at (-5,0) {\textbf{Timing \enspace p.~9}\\9 of 18 at 12:40};
\node[src] (overlap) at (0,0) {\textbf{Overlap \enspace p.~9}\\48 of 138 on 2 or 3 pages};
\node[src] (reach) at (5,0) {\textbf{Visibility \enspace p.~28}\\Very limited};
\node[dst] (coord) at (-3.75,-2.35) {\textbf{J3 \enspace Coordination}\\Evidence favours coordination};
\node[dst] (effect) at (3.75,-2.35) {\textbf{J4 \enspace Effect}\\Electoral impact remains unknown};
\draw[edge] (timing.south) -- node[verb]{support} ([xshift=-1.25cm]coord.north);
\draw[edge] (overlap.south) -- node[verb]{support} ([xshift=1.25cm]coord.north);
\draw[edge] (overlap.south) -- node[verb]{context} ([xshift=-1.25cm]effect.north);
\draw[edge] (reach.south) -- node[verb]{support} ([xshift=1.25cm]effect.north);
\end{tikzpicture}
\end{center}
\tcaption{Figure 4.}{Each arrow summarises one \code{evidence-use} Object. It \code{references} a passage and \code{describes} a judgment. All four uses have \code{shared-origin}. The overlap Attribute is stored once.}

\lead{J3 and J4. Change the question.}
People following the same election might independently visit several pages. The burst strengthens the case for coordinated amplification at operation level. It cannot classify every commenter. At campaign level, VIGINUM reports very limited online visibility despite repeated amplification attempts~\cite[p.~28]{viginum}. The count measures participation. The visibility assessment concerns reach. Neither measures persuasion. The electoral effect remains unknown.

\lead{F4. Keep the finding with its author.}
J4 cites a separate \code{investigative-finding}. Only its \code{finding} Attribute carries \code{established} for VIGINUM's conclusion that the campaign met the criteria for foreign digital interference. The report leaves the precise identities and roles of the operators unresolved~\cite[pp.~1, 28]{viginum}.

The Rokh Solis entry in the \code{fimi-ims} galaxy~\cite{rokh} links the impersonation of an association and inauthentic commenting to DISARM T0099.003 and T0116.001 respectively~\cite[pp.~7--9]{viginum}. These are catalogue mappings of behaviours. The Event works without the cluster. A PyMISP 3.0.0 round trip and read-only retrieval through the Event view and JSON search preserved eight Objects, 40 Attributes, ten Object References and five tags. Only F4 matched \code{established}.

\newpage
\section{Can the recipient reconstruct the correction?}
We used the MISP Book's \code{lydora-analyst-data.json}~\cite{book}, the compact graph in Figure~1. Each Relationship appears in an Event-level list with explicit source type and UUID. All three originate on N2. To satisfy converter input conventions we added a fictional organisation, empty Object, Tag and Galaxy lists and Attribute timestamps copied from the Event. These additions supply no evidence.

\lead{Method.}
We compared the PyMISP 3.0.0 release with the merge of the Relationship source fix into PyMISP's main branch (\code{19175a0})~\cite{client}. We used Python 3.12.14 and kept misp-stix 2026.12.10 and \code{stix2} 3.0.2 fixed~\cite{converter,stix}. First we loaded and serialised the Event in PyMISP alone. Then we passed either the original dictionary or the loaded object to the Structured Threat Information Expression (STIX) 2.1 exporter. We serialised the bundle, parsed it allowing custom objects and used the converter's internal STIX-to-MISP importer.

A link matches when its UUID, source type and UUID, verb, and destination type and UUID match the input. We compared the Opinion's UUID, typed subject, comment and score, treating 15 and its decimal string as equivalent. We also checked Event identity, Attribute identifiers, types and values, and the Notes' identifiers, subjects and text.

{\small
\begin{tabularx}{\linewidth}{@{}Ycccc@{}}
\toprule
& \multicolumn{2}{c}{\textbf{PyMISP 3.0.0}} & \multicolumn{2}{c}{\textbf{PyMISP \code{19175a0}}} \\
\cmidrule(lr){2-3}\cmidrule(lr){4-5}
\textbf{Test path} & Links & Opinion on & Links & Opinion on\\
\midrule
PyMISP only & 0 of 3 & N1 & 3 of 3 & N1\\
Dictionary to STIX and back & None & Event & None & Event\\
Loaded object to STIX and back & None & Event & None & Event\\
\bottomrule
\end{tabularx}\par}
\tcaption{Table 4.}{Matching links among those returned. Here, 0 of 3 means three links with the wrong source. None means no links returned. A faithful handover has three matches and an Opinion on N1.}

\lead{Results.}
All paths retained the two Notes and both Attributes under the stated checks. PyMISP 3.0.0 returned three Relationships but attributed them to the Event. A count alone would have missed the error. The merged client preserved N2 as the source of all three. Both clients kept the Opinion on N1 when used alone.

Neither STIX path produced a STIX Relationship object. After reimport, all three MISP links were missing and the Opinion addressed the Event, even for the dictionary input. A recipient would see disagreement without knowing which assessment it concerned. The exporter warned about unmapped text Attributes. Their values survived through a custom representation. These results concern one conversion path and one fixture. They cannot establish how other STIX implementations handle Analyst Data.

\lead{Reproducibility.}
The \href{https://github.com/adulau/fimi-misp-paper/tree/b77867b56e88731795a78f9fe16c8ac736265359/experiments}{companion experiment} includes the code, fixture location and digest, client revision and expected outputs. Run \code{sh experiments/reproduce.sh} in the documented environment. No MISP server or access to personal data is required.

\newpage
\section{What an analyst can deploy and verify}
\href{https://github.com/MISP/MISP/releases/tag/v3.0.2}{MISP 3.0.2} includes an optional Review tab and exports Analyst Data attached to other Analyst Data. These features answer different questions. Review shows which records a team has examined locally. The export lets a partner follow a correction back to its sources and the assessment it replaces.

On 24 December 2026 we verified that the \href{https://github.com/MISP/MISP/tree/316ebb14cc6af5c1dff134f94196f765f4d83c21}{\code{v3.0.2} release at \code{316ebb14}} has the same source tree as \href{https://github.com/MISP/MISP/tree/728a39298af766321467636aa48a60ff29471158}{\code{728a392}}, used for the live tests and screenshots on 23 December. The earlier build \href{https://github.com/MISP/MISP/tree/3d474892e77037c234e23d0b4bd9afac4cbd884a}{\code{3d47489}} displayed the same version but lacked both changes. If Review is missing, check the installed revision and the setting in Table~5.

{\small
\begin{tabularx}{\linewidth}{@{}L{.27\linewidth}Y@{}}
\toprule
\textbf{Analyst's question} & \textbf{What the team can do in MISP}\\
\midrule
What should we collect? & Use the FIMI incident review prompts to record the question, source and observation window. Load the Event template separately or copy its prompts into a private Event Report~\cite{book,template}.\\
Do two reports count twice? & Use \code{evidence-use} to link each report to a judgment and record any shared origin. Use \code{collection-scope} to distinguish missing access from a search with no results~\cite{objects}.\\
What does this finding establish? & Keep the authority's finding separate from the analyst's judgment. Search for the exact conclusion tag. The \href{https://github.com/MISP/MISP/blob/316ebb14cc6af5c1dff134f94196f765f4d83c21/app/Model/Taxonomy.php\#L63-L73}{catalogue updater} skips Attribute-only taxonomies, so check imported tags directly~\cite{tax}.\\
Have we seen this activity before? & Look up a set by UUID in the bundled \code{fimi-ims} galaxy. Check the evidence for any attribution independently~\cite{galaxy,rokh}.\\
Which assessment did the reviewer dispute? & Write a new Note, link it to the old one with \code{supersedes} and leave the Opinion attached to the assessment it disputes~\cite{book}.\\
What still needs review? & After the database migration, ask an administrator to enable \code{MISP.event\_evidence\_review} (off by default). Filter pending records and mark work completed for the local organisation~\cite{queue}.\\
What can a partner verify? & Export Event JSON with \code{includeAnalystData}. Resolve the links in the recipient's copy~\cite{core}. Check any conversion separately against Table~4~\cite{client,converter}.\\
\bottomrule
\end{tabularx}\par}
\tcaption{Table 5.}{Seven questions for an analyst using MISP 3.0.2, from collection through handover.}

\subsection{What changed in Event JSON?}
We requested Lydora through \code{/events/restSearch} with \code{includeAnalystData}. The correction N2 carried all three outgoing Relationships. Build \code{3d47489} returned two reverse references on the source Attributes and omitted the link to N1. The missing link prevented a recipient from tracing the revision.

The updated exporter follows visible replies by parent type and UUID~\cite{core}. The separate two-instance test in MISP \gh{MISP}{11440} recovered all six records after reimport via \code{/events/add}. A Relationship may point outside the export. An older file missing a link requires a fresh export or a separate transfer.

\lead{Check the recipient's copy.}
Resolve both endpoints by type and UUID. N2 should have two \code{supported-by} links to C1 and R3 and one \code{supersedes} link to N1. The Opinion of 15 belongs to N1. If a target is missing, record the gap. A link alone cannot establish what the recipient was able to examine.

\newpage
\subsection{How can a desk finish reviewing a claim it disputes?}
Analyst feedback during development highlighted two practical needs. Show pending items alongside the evidence and keep the case open when the reviewer clicks outside the list. MISP 3.0.2 provides a dedicated \textbf{Review} tab~\cite{queue}. Filter the queue by Attribute or Object type, select pending or reviewed records and open one beside the list. Separate buttons add a Note, an Opinion or a Relationship.

In Lydora, the Event, two Attributes and two Notes all started \textbf{Pending}. We chose \textbf{All} in the Note row, opened N1 and selected \textbf{Mark as reviewed}. The Opinion of 15 still disputed N1. The next pending Note opened automatically.

\begin{center}
\includegraphics[width=\linewidth]{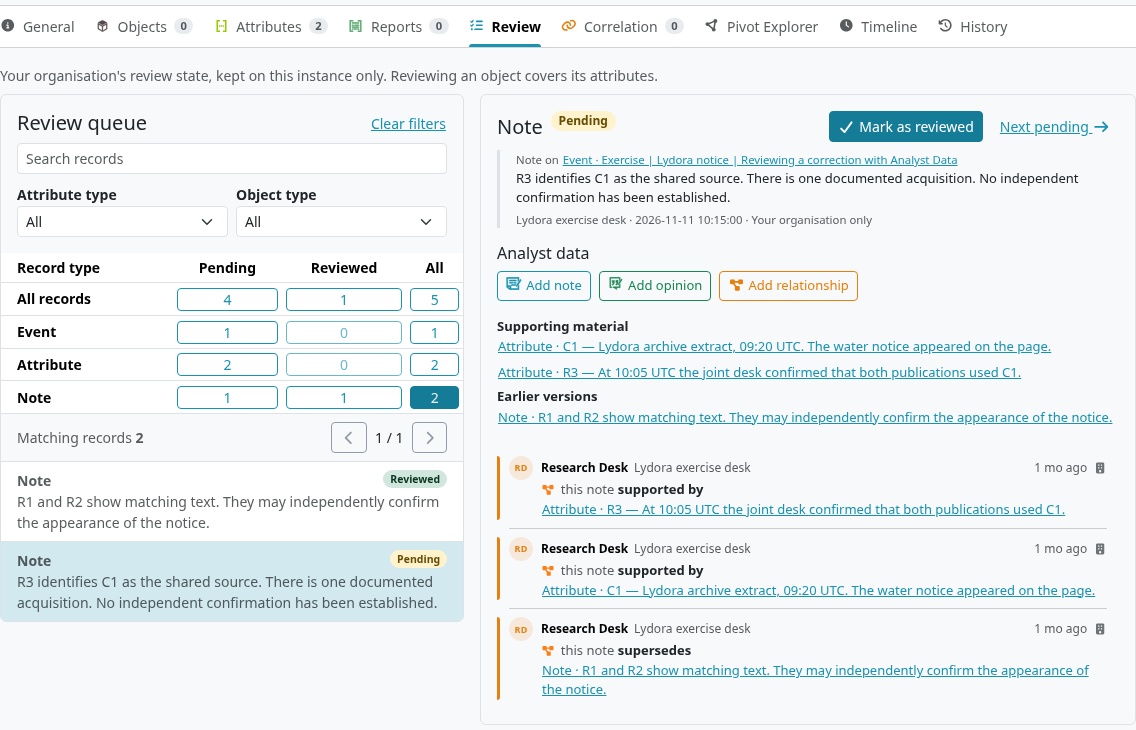}
\end{center}
\tcaption{Figure 5.}{After the analyst marked N1 as reviewed, the tab opened N2. Under \textbf{Supporting material}, C1 documents appearance and R3 explains the shared origin. \textbf{Earlier versions} leads back to N1 and the dissent.}

\lead{What travels.}
MISP stores the last reviewer and time locally for each record UUID and organisation. A read-only colleague saw the same counts and had no marking controls. A mark conveys no approval. Our Event JSON search with Analyst Data returned both Notes, the Opinion on N1 and all three links from N2. The mark stayed on the instance.

\lead{What needs another look.}
A later timestamp on an Attribute, Object or Event Report puts it back under \textbf{Pending} as \textbf{Changed}. Editing a Note clears its marks. A synchronised edit dated before the local review can leave a record marked reviewed. Marking the Event covers only its own row. Marking the Mueller finding F1 covered all six fields of that Object.

\lead{Working across many records.}
The database counts and pages the queue separately from the open record. A synthetic Event with 1,100 standalone Attributes and one direct Note produced 1,102 rows including the Event, with eight on the first page and six on page 138. We marked the last Attribute, edited its comment and saw it return to \textbf{Pending}. The \href{https://github.com/adulau/fimi-misp-paper/blob/ef0a338d98826ea84993a3fa746953fd1a5d26e2/screenshots/review.md}{illustrated exercise} checks navigation and state changes. It measures neither latency nor maximum event size.

\newpage
\section{Discussion}
\subsection{Adopting another framework}
Consider a partner that asks whether an apparent increase in reach reflects a change in platform access. The analyst can first document the two observation windows as separate collection-scope Objects. Record which languages and channels each covered and whether the same measurement provider supplied both estimates. A newly accessible channel can explain a larger count in the absence of a change in dissemination.

If the partner later requires a comparable reach measure, define the population, unit, interval, collection method, exclusions and treatment of duplicate views before agreeing on a field. Look for an existing template that carries those meanings. Where a new template is justified, publish its identifier, version, valid values and an example with missing data. Compare exports from old and new clients. Retain the original label and definition where two frameworks disagree. Such a change could be piloted on a small set of cases before revisiting earlier observations.

\subsection{Responsible sharing}
Begin with an unpublished, organisation-only Event. Keep publication URLs out of automated detection feeds unless independently justified. Review correlation settings for sensitive text and personal identifiers. Retain only evidence necessary for the stated purpose, document its permitted use and set a review date~\cite[p.~9]{guide}. An assessor's access to original material conveys no permission to redistribute it. Check the Event Report, filenames and quoted passages for disclosures even if an underlying Attribute is withheld.

A handover can legitimately be incomplete. Where permitted, explain that the recipient cannot inspect a source and qualify the assessment accordingly. If even the existence of a source is sensitive, use an approved summary or withhold the judgment. Never create an apparently independent public source merely to replace a restricted one.

\subsection{Limits and evaluation}
The Mueller and Rokh Solis exercises encode public reports. We did not independently verify their underlying evidence. The Lydora fixture contains one correction, two source Attributes and a single dissent. It cannot evaluate competing revisions, cross-event access, translation quality, source independence in the field or the validity of an attribution. Table~4 reports deterministic checks on one graph. It gives no estimate of a failure rate. The exercise also leaves open how much extra documentation analysts can sustain.

A field evaluation could give independent teams the same cases with repeated reporting, disputed origins and restricted sources. Compare ordinary narrative handovers with the structured workflow. Measure correct recovery of the current judgment, provenance and dissent, erroneous claims of independence, completion time and unintended disclosure. Report disagreements separately for ambiguous cases.

\section{Conclusion}
MISP 3.0.2 and the cited libraries support a complete FIMI and disinformation analysis workflow from intake through assessment, review, correction and handover. In Lydora, an authorised recipient can trace two publications to one capture, read the objection to the first assessment and inspect the correction. The same approach distinguishes a public finding from an analyst's interpretation in the Mueller case and coordinated activity from electoral effect in Rokh Solis. For handover, check the export on the installed build and resolve the links on receipt. The tested STIX conversion loses them.

\newpage
\begingroup
\small
\setlength{\parskip}{1pt}

\endgroup
\end{document}